\documentclass[aps,prd,reprint,showpacs,nofootinbib,superscript address]{revtex4-2}
\usepackage[utf8]{inputenc}
\usepackage{scalerel,stackengine}
\usepackage{physics}
\usepackage{tocbasic}
\usepackage{amssymb}
\usepackage{upgreek}
\usepackage{hhline}
\usepackage{amsmath}
\usepackage{mathtools}
\usepackage[dvipsnames]{xcolor}
\usepackage{multirow,tabularx}
\usepackage{siunitx}
\usepackage{graphicx}
\usepackage{etoolbox}
\usepackage{notoccite}
\usepackage{natbib}
\usepackage{mathrsfs}
\usepackage{tensor}
\usepackage{subcaption}
\usepackage{accents}
\usepackage{fancyvrb}
\usepackage{booktabs}

\def\non{\nonumber\\}
\def\be{\begin{equation}}
\def\ee{\end{equation}}
\def\bea{\begin{eqnarray}}
\def\eea{\end{eqnarray}}

\newcommand{\Kum}{\texttt{Kummitus}}
\newcommand{\KumII}{\texttt{Kummitus-2.0}}

\DeclareTOCStyleEntry[numwidth=20pt,linefill=\bfseries\TOCLineLeaderFill]{tocline}{section}
\DeclareTOCStyleEntry[entryformat=\textit,numwidth=10pt,linefill=\TOCLineLeaderFill]{tocline}{subsection}
\DeclareTOCStyleEntry[entryformat=\textit,numwidth=10pt,linefill=\TOCLineLeaderFill]{tocline}{subsubsection}

\usepackage{hyperref}
\hypersetup{%
     colorlinks = true,%
     linkcolor = Blue,%
     citecolor = Blue,%
     filecolor = Blue,%
     urlcolor = Blue%
     }%
\usepackage[capitalize,nameinlink]{cleveref}
\crefname{paragraph}{paragraph}{paragraphs}
\Crefname{paragraph}{Paragraph}{Paragraphs}

\begin{document}

\title{\texttt{Kummitus} updated: a simple and fast algorithm for spectroscopy with many copies}

\author{Carlo Marzo}
\email{carlo.marzo@kbfi.ee}
\affiliation{Laboratory for High Energy and Computational Physics, NICPB, R\"{a}vala 10, Tallinn 10143, Estonia}

\begin{abstract}   
Many models of current interest contain several fields carrying the same Lorentz representation, coupled at the quadratic level through kinetic and mass matrices: kinetically mixed vectors, Stueckelberg multiplets, bi- and multi-gravity, auxiliary-field formulations of gravity and multiplets of higher-spin fields.
We present \KumII{}, which extends the computation of the gauge-invariant saturated propagator of the \Kum{} toolbox~\cite{Marzo:2026yjg} to an arbitrary number of fields, including antisymmetric rank-2 field content.
We test it on 28 models, from kinetically mixed vectors to a pair of massive spin-3 fields, and recover the spectra known in closed form, with computing times on a laptop ranging from a fraction of a second to about a quarter of an hour.
\end{abstract}
\maketitle

\section{Introduction}
The study of the free spectrum is of paramount importance in relativistic quantum theories. A local field carries more Poincare representations than can be made unitary, and it is the quadratic part of the Lagrangian that,
in the perturbative regime, decides which particles propagate, with what mass and with what norm. For fields of high rank, the mismatch between particles and field components grows ever wider,
and with it the danger of spreading ghosts and tachyons across the physical spectrum.

High-rank fields are, nevertheless, at the centre of much of current model building. In metric-affine gravity, for instance, the independent connection introduces a rank-3 field, with a rich and often pathological
 spectrum~\cite{Percacci:2020ddy,Lin:2018awc,Marzo:2021iok,Barker:2024ydb,Percacci:2025oxw}, whose healthy sectors are not guaranteed to survive radiative corrections~\cite{Marzo:2024pyn}. Fields of rank 3 and higher are also the natural language of massless and massive higher spins~\cite{Fronsdal:1978rb,Singh:1974qz,Campoleoni:2012th,Barker:2025bpe}.
Antisymmetric tensors have also enjoyed renewed attention lately, thanks to the double-copy idea~\cite{Bern:2010ue,Bern:2019prr,Ferrero:2020vww}, which links products of Yang--Mills theories to the (linear) spectrum of
gravity accompanied by a dilaton and a Kalb--Ramond field~\cite{Anastasiou:2018rdx}.

For a long time, the complexity of these representations confined the spectral analysis to favourable templates, or to indirect arguments on the sign of the norm~\cite{VanNieuwenhuizen:1973fi,Sezgin:1979zf,Sezgin:1981xs}. 
The gauge-invariant saturated propagator offers a direct alternative and supports a direct component-wise determination using tools from simple linear algebra. 
It was at the core of the systematic study of Poincar\'e gauge theories of Ref.~\cite{Lin:2018awc}, and was then applied to mixed Lagrangians with fields up to rank 3~\cite{Marzo:2021esg} and to generic tensor fields~\cite{Barker:2024juc}. Two public tools now implement it, \texttt{PSALTer}~\cite{Barker:2024juc} and \Kum{}~\cite{Marzo:2026yjg}. The latter follows a minimal algorithm that works directly on the components of the fields, and its first release was meant to show that such a direct route exists.

That release left out a common situation, that of several fields in the same Lorentz representation, coupled to each other through kinetic and mass matrices. 
This is the case for the kinetic mixing of abelian gauge fields~\cite{Holdom:1985ag}, for the Stueckelberg extensions of the Standard Model~\cite{Kors:2004dx},
for deconstructed dimensions~\cite{Arkani-Hamed:2001kyx,Arkani-Hamed:2002bjr}, for bimetric and multimetric gravity~\cite{Hassan:2011zd,Hassan:2012wr,Hinterbichler:2012cn,Schmidt-May:2015vnx,Baldacchino:2016jsz},
for quadratic gravity~\cite{Stelle:1976gc} in its auxiliary-field form~\cite{Hindawi:1995an}, and for the multiple 3-forms of flux landscapes~\cite{Bousso:2000xa}.
In all these models masses, norms and gauge symmetries belong to combinations of the copies, and cannot be read field by field.

The obstacle in the first release was one of bookkeeping: every type of field owned a fixed set of projector labels, so that a second vector could not be told apart from the first (Sec.~\ref{sec:copies}).
In this work we present the natural and needed upgrade, \KumII{}, which removes this limitation. The user can declare any number of fields, including copies of the same representation, while the algebra of the spin projectors is left untouched. We also add the antisymmetric rank-2 field, together with its mixing with all the other fields. We test the code on a suite of 28 models, from kinetically mixed vectors to a pair of massive spin-3 fields, comparing the output with the spectra known in closed form. The computing time on a laptop goes from a fraction of a second to about a quarter of an hour.

The paper is organized as follows. Section~\ref{sec:satprop} reviews the construction of the saturated propagator, and Sec.~\ref{sec:copies} extends it to many copies. Section~\ref{sec:changes} describes the new features of the code, and Sec.~\ref{sec:examples} presents the benchmark models, with their spectra and computing times.

The code is publicly available\footnote{\texttt{https://github.com/CarloO3/Kummitus}} under the GNU General Public License v3.0.

\section{The saturated propagator approach}\label{sec:satprop}
Among alternative options, we built on the saturated propagator as it encodes all the relevant properties that determine the spectrum,
 while efficiently disposing of spurious gauge artifacts. Moreover, it offers the simplest route to an unambiguous algorithmic 
implementation of field manipulations using their component form. Here, we summarize the construction of Ref.~\cite{Marzo:2026yjg},
to which we refer for details and notation~\cite{Percacci:2020ddy,Marzo:2021esg}. All the following steps are conveniently written in momentum space, and the metric signature is $(+,-,-,-)$.
Given a set of fields $\Phi$, possibly including mixing at quadratic order and coupled to a classical source $J$
\begin{equation}\label{eq:action}
\begin{aligned}
\mathcal S=\frac12\int d^4q\,\Big(&\Phi(-q)\,K(q)\,\Phi(q)\\
&+J(-q)\Phi(q)+J(q)\Phi(-q)\Big),
\end{aligned}
\end{equation}
the spin-projector operators (SPO) $P^{i,j}_{\{S,p\}}$ decompose the kinetic operator sector by sector,
\begin{equation}\label{eq:spo}
K(q)=\sum_{S,p,i,j} a^{\{S,p\}}_{i,j}\,P^{i,j}_{\{S,p\}},
\end{equation}
where $i,j$ label the occurrences of the spin-parity sector $S^p$ carried by the fields.
In this language, gauge symmetries manifest themselves in the null vectors $X^s$ of the matrices $a^{\{S,p\}}$. Accordingly, gauge fixing
is imposed by selecting a non-degenerate sub-matrix $\tilde a^{\{S,p\}}$, duly compensated by the use of a constrained source
\begin{equation}\label{eq:constraints}
X^{*}{}^s_j\,P^{i,j}_{\{S,p\}}\,J(q)=0 .
\end{equation}
With $\tilde J$ a solution of Eq.~\eqref{eq:constraints} and $\tilde b^{\{S,p\}}=(\tilde a^{\{S,p\}})^{-1}$, the gauge-invariant saturated propagator is
\begin{equation}\label{eq:satprop}
\mathcal D_S(q)=\tilde J^{*}(q)\Big(\sum_{S,p,i,j}\tilde b^{\{S,p\}}_{i,j}\,P^{i,j}_{\{S,p\}}\Big)\tilde J(q).
\end{equation}
\Kum{} solves Eq.~\eqref{eq:constraints} in components, in the rest frame $q=(\omega,\vec 0)$ at the massive candidate poles (the zeros of $\det\tilde a^{\{S,p\}}$) and in the frame $q=(\omega,0,0,\kappa)$ at $q^2=0$. It then expands $\mathcal D_S$ in a Laurent series around each pole. The same treatment of the massless poles was used in Ref.~\cite{Lin:2018awc} for Poincar\'e gauge theories.
While it is true that, in general, higher-order poles would signal non-unitary propagation, \Kum{} does not impose any interpretation
and gives full access to the propagator, for the users to exercise their favourite system of belief. This unbiased form of the saturated propagator
is directly accessible via routines such as \texttt{LatestPropMassive} and \texttt{LatestPropMassless}. Nevertheless, 
when the poles are simple, built-in routines compute the eigenvalues of the residue matrix and their multiplicity.

\section{Allowing for many copies}\label{sec:copies}
In the first release of \Kum{} the indices $i,j$ of Eqs.~\eqref{eq:spo}--\eqref{eq:satprop} were the labels of the projectors, and each field type owned a fixed set of unique labels: in the $0^+$ sector, for instance, the labels $1$--$4$ belong to the rank-3 field, $5,6$ to the symmetric rank-2 field, $7$ to the vector and $8$ to the scalar. The reason was contingent in nature, as we followed
the labelling of Ref.~\cite{Percacci:2020ddy}. In our original \Kum{}, a further copy of a representation, say a second vector, would carry the same labels as the first,
 and their sector entries could not be told apart. This was an obvious limitation, which would seem to forbid the application
 of the simple \Kum{} algorithm to the interesting case of model-building with several fields in the same representation.
 Nevertheless, the SPO themselves act on Lorentz indices only, so a smooth extension leaving the
projector algebra untouched appeared as easy as it was necessary, with only minimal changes to the bookkeeping, mainly in three places.

\paragraph*{1. Sector basis.} An element of the sector $S^p$ is the pair $(f,i)$ of a field $f$ and a projector label $i$ carried by that field. For $N_\Phi$ fields the basis of each sector is the union of the labels of 
all fields that contain $S^p$; for example, the $0^+$ sector of two symmetric rank-2 fields $H^1$, $H^2$ has the basis $\{(H^1,5),(H^1,6),(H^2,5),(H^2,6)\}$.

\paragraph*{2. Sector matrices.} The coefficients of Eq.~\eqref{eq:spo} become
\begin{equation}\label{eq:aelement}
a^{\{S,p\}}_{(f,i),(g,j)} = \frac{1}{2S+1}\, P^{i,j}_{\{S,p\}}{}^{\mu_1\dots\mu_{r_f}\,\nu_1\dots\nu_{r_g}}\; T^{fg}_{\mu_1\dots\mu_{r_f}\,\nu_1\dots\nu_{r_g}}\,,
\end{equation}
with $r_f$ the rank of $f$ and $T^{fg}=\delta^2\mathcal S/\delta\Phi^f\delta\Phi^g$ the second variation of the action, computed once per ordered pair of fields present in the action. 
The projector depends only on the labels and the second variation only on the fields, so that the first $r_f$ indices of the projector are always contracted with the row field and the next $r_g$ with the column field.
This is a simple edit of the original \Kum{}.

\paragraph*{3. Constraints and propagator.} Each field has its own source $J^f$, and Eqs.~\eqref{eq:constraints}--\eqref{eq:satprop} now read
\begin{align}
&\sum_{(g,j)} X^{*}{}^s_{(g,j)}\,P^{i,j}_{\{S,p\}}\,J^{g}=0, \\
&\mathcal D_S=\sum_{S,p}\;\sum_{(f,i),(g,j)}\tilde J^{f\,*}\;\tilde b^{\{S,p\}}_{(f,i),(g,j)}\,P^{i,j}_{\{S,p\}}\;\tilde J^{g}.
\end{align}

Nothing else changes. The frames, the solution of the constraints, the Laurent expansion and the diagonalization of the residues act on the enlarged set of source components $\{J^f\}$ exactly as before. 
Gauge fixing still selects a non-degenerate sub-matrix of each $a^{\{S,p\}}$. When, as is often the case, several choices are possible, \KumII{} keeps the lower-rank fields.
Importantly, these three steps replace the sixteen field-by-field cases of our first release by a single generic expression. Consequently, additional copies
require no new code, and new representations require only their projectors. This leaves a simple route to future generalizations (such as parity-odd terms and higher-spin particles).

\section{\KumII{}: extensions and use}\label{sec:changes}

\subsection{Declaring fields}
The built-in \emph{legacy} fields $A_{\mu\nu\rho}$, $H_{\mu\nu}$, $V_\mu$, $S$ of \Kum{} are kept, with unchanged names, for nostalgic ties to a different world. 
Further fields, including any number of copies of the same type, can now be declared after loading the package:
\begin{verbatim}
DeclareField[V2, "vector"]
DeclareField[A2, "rank3",
   "Symmetry" -> "TotallySymmetric"]
\end{verbatim}
Each call defines the field, its perturbation and its source and conjugate source (\texttt{V2J}, \texttt{V2Jc}). Each rank-3 field may carry its own index symmetry, so a theory may contain, for example,
 a Fronsdal field and a 3-form at once. Within a sector, fields are ordered by rank and then by declaration order, so that the gauge-fixing procedure removes the higher-rank fields first and, at equal rank, the later-declared copies.

\subsection{Antisymmetric rank-2 field}
A missing piece of the classification of Ref.~\cite{Marzo:2026yjg} was the antisymmetric rank-2 field $B_{\mu\nu}$. 
In order to include it, the projector library was extended with the $1^+$ and $1^-$ projectors,
\begin{equation}
B_{\mu\nu}\supset 1^+_4\oplus 1^-_9\,,
\end{equation}
completing the classification of Eq.~(1) of Ref.~\cite{Marzo:2026yjg}. The diagonal projectors can be found in Ref.~\cite{Sezgin:1979zf},
\begin{align}
P^{4,4}_{\{1,+\}}{}_{\mu\nu,\rho\sigma} &= \tfrac12\big(\theta_{\mu\rho}\theta_{\nu\sigma}-\theta_{\mu\sigma}\theta_{\nu\rho}\big),\\
P^{9,9}_{\{1,-\}}{}_{\mu\nu,\rho\sigma} &= \tfrac12\big(\theta_{\mu\rho}\omega_{\nu\sigma}-\theta_{\mu\sigma}\omega_{\nu\rho}-\theta_{\nu\rho}\omega_{\mu\sigma}+\theta_{\nu\sigma}\omega_{\mu\rho}\big),
\end{align}
where $\theta$ and $\omega$ are the transverse and longitudinal projectors. The only work needed was then to find all the possible
mixing projectors with the other fields in the $1^\pm$ sectors. This problem has a tedious but straightforward solution: one writes
generic ansatzes and fixes their coefficients by imposing the projector algebra. The new field can be accessed via the label \texttt{"rank2anti"}, as in
\begin{verbatim}
DeclareField[B,  "rank2anti"]
\end{verbatim}

\subsection{Helicity basis}
The helicity decomposition of the massless propagator, \texttt{TensorToHelicity[]}, now covers every declared field. 
The built-in fields keep the amplitudes \texttt{sv[h,i]}, \texttt{sh[h,i]}, \texttt{sa[h,i]}, \texttt{ss[h,i]} and the newly added antisymmetric field uses \texttt{sb[h,i,B]}. Any other field carries its name as a third argument,
 \texttt{sv[h,i,V2]}.

\section{AI assistance}
The core of the analysis lies in the routines developed for the first release of \Kum{}~\cite{Marzo:2026yjg}: the construction of the spin-parity sector matrices, the solution of the source constraints and the extraction 
of poles and residues are unchanged. We used Claude (Opus 5.5 and 5.6), through Claude Code~\cite{claudecode2024}, to efficiently extend these routines from a fixed number of field slots, one for each rank, to any number of
 copies of each field, and to introduce the \texttt{DeclareField} interface of Sec.~\ref{sec:changes}. The spin projectors needed for the antisymmetric rank-2 field, including its mixing with the other fields, 
 were computed exclusively by us, using routines from \cite{Marzo:2021esg}.
 The tedious systematic testing of the many models, the collecting of timings and results reported in Sec.~\ref{sec:examples}, as well as the consequent framing of such results in the draft, is the part of the paper we 
 offloaded, cheerfully and aggressively, to the AI assistent. 
 Finally, some parts of the text were also drafted or polished with the AI assistant, starting from our own draft and under our revision. We take full responsibility for the content of the paper.

\section{Usage and examples}\label{sec:examples}

\subsection{Workflow and timing protocol}
The workflow is that of Ref.~\cite{Marzo:2026yjg}, with \texttt{DeclareField} calls added after loading the package:
\begin{verbatim}
Get["Kummitus.wl"];
DeclareField[H2, "rank2sym"];
SourceDeclare[model];
CompSatProp[model];
ComputeMasslessStates[]
ComputeMassiveStates[]
\end{verbatim}
All models below are collected in the files \texttt{MultiGravitonModels.wl}, \texttt{KalbRamondModels.wl} and \texttt{KummitusBenchmarks.nb} of the repository. Each was run in a fresh kernel on a laptop with an Intel Core Ultra 9 285H processor and 30\,GB of memory (Ubuntu 24.04, Wolfram Mathematica 14.0, \texttt{xAct} with \texttt{xTensor} 1.1.5 and \texttt{xTras} 1.4.2). The evaluation runs on a single core. Table~\ref{tab:timing} lists the wall-clock time of each step: \texttt{SourceDeclare} (component rules of the sources), \texttt{CompSatProp} (sector matrices, gauge fixing, poles and saturated propagator) and the residue extraction at the massless and massive poles. Loading the package and \texttt{xAct} takes about one second and is not included. Throughout, $m$, $\varepsilon$, $\alpha$, $\delta$, $\mu_{1,2}$, $M_{1,2}$ are free parameters, and the residues are quoted as returned by \Kum{}: their absolute normalization depends on the basis of source components, while their number and sign are basis independent.

\begin{table*}
\caption{Spectra returned by \KumII{} for the benchmark models. For each pole $q^2$ the residues are listed with their multiplicity. ``none'' marks a candidate pole with no propagating state (pure gauge, or no polarization).}
\label{tab:results}
\begin{ruledtabular}
\begin{tabular}{lll}
Model & Fields & Pole: residues\\
\hline
\multicolumn{3}{l}{\textit{Single-copy baselines}}\\
Proca & $V$ & $m^2$: ${1}^{\times3}$\\
Massive 2-form & $B$ & $m^2$: ${4}^{\times3}$\\
Fierz--Pauli & $H$ & $m^2$: ${2}^{\times3}$, ${1}^{\times2}$\\
Massive 3-form & $C$ & $m^2$: $36$\\
Fronsdal & $A$ & $0$: ${\frac{5}{2}}^{\times2}$\\
Singh--Hagen & $A,\,S$ & $\mu _1^2$: $6$, ${3}^{\times3}$, ${\frac{11}{5}}^{\times3}$\\
\addlinespace
\multicolumn{3}{l}{\textit{Vectors and scalars}}\\
Kinetic mixing & $V^{1,2}$ & $0$: ${1}^{\times2}$; $\frac{m^2}{1-\varepsilon ^2}$: ${\frac{\varepsilon ^2+1}{1-\varepsilon ^2}}^{\times3}$\\
Stueckelberg $Z'$ & $V^{1,2},\,S$ & $0$: ${1}^{\times2}$; $M_1^2+M_2^2$: ${1}^{\times3}$\\
Maxwell ring, $N=4$ & $V^{1,\dots,4}$ & $0$: ${1}^{\times2}$; $2 m^2$: ${1}^{\times6}$; $4 m^2$: ${1}^{\times3}$\\
Proca triplet & $V^{1,2,3}$ & $2 m^2$: ${1}^{\times3}$; $\left(2-\sqrt{2}\right) m^2$: ${1}^{\times3}$; $\left(2+\sqrt{2}\right) m^2$: ${1}^{\times3}$\\
Stueckelberg pair & $V^2,\,S^2$ & $0$: none; $m^2$: ${1}^{\times3}$\\
Two Maxwell fields & $V^{1,2}$ & $0$: ${1}^{\times4}$\\
Scalar pair & $S^{1,2}$ & $0$: $1$; $2 m^2$: $1$\\
\addlinespace
\multicolumn{3}{l}{\textit{Antisymmetric rank 2}}\\
Kalb--Ramond & $B$ & $0$: $4$\\
Stueckelberg 2-form & $B,\,V$ & $0$: none; $m^2$: ${4}^{\times3}$\\
Two 2-forms & $B^{1,2}$ & $0$: $4$; $2 m^2$: ${4}^{\times3}$\\
\addlinespace
\multicolumn{3}{l}{\textit{Symmetric rank 2}}\\
Bigravity & $H^{1,2}$ & $0$: $2$, $1$; $2 m^2$: ${2}^{\times3}$, ${1}^{\times2}$\\
Kinetic metric & $H^{1,2}$ & $0$: $\frac{1}{\varepsilon +1}$, $\frac{2}{\varepsilon +1}$, $\frac{2}{1-\varepsilon }$, $\frac{1}{1-\varepsilon }$\\
Bigravity, $\alpha$ & $H^{1,2}$ & $0$: $\frac{4}{\alpha ^2+1}$, $\frac{2}{\alpha ^2+1}$; $\frac{\left(\alpha ^2+1\right) m^2}{\alpha ^2}$: ${\frac{\alpha ^4+1}{\alpha ^2 \left(\alpha ^2+1\right)}}^{\times2}$, ${\frac{2 \left(\alpha ^4+1\right)}{\alpha ^2 \left(\alpha ^2+1\right)}}^{\times3}$\\
Trimetric star & $H^{1,2,3}$ & $0$: $2$, $1$; $m^2$: ${2}^{\times3}$, ${1}^{\times2}$; $3 m^2$: ${2}^{\times3}$, ${1}^{\times2}$\\
Three-site ring & $H^{1,2,3}$ & $0$: $2$, $1$; $3 m^2$: ${2}^{\times6}$, ${1}^{\times4}$\\
Aux.\ quadratic gravity & $H^{1,2}$ & $0$: $2$, $1$; $m^2$: ${-4}^{\times3}$, ${-2}^{\times2}$\\
FP violated (massless dir.) & $H^{1,2}$ & $0$: $2$, $1$; $2 m^2$: ${2}^{\times3}$, ${1}^{\times2}$\\
FP violated (massive dir.) & $H^{1,2}$ & $0$: $2$, $1$; $2 m^2$: ${2}^{\times3}$, ${1}^{\times2}$; $-\frac{(4 \delta +3) m^2}{\delta }$: $-\frac{6+12 \delta +7 \delta ^2}{2 \delta ^2}$\\
Weyl pair & $H^{1,2}$ & $0$: higher-order pole\\
\addlinespace
\multicolumn{3}{l}{\textit{Rank 3}}\\
Two 3-forms & $C^{1,2}$ & $0$: none; $2 m^2$: $36$\\
Fronsdal pair & $A^{1,2}$ & $0$: ${\frac{5}{2 (\varepsilon +1)}}^{\times2}$, ${\frac{5}{2 (1-\varepsilon )}}^{\times2}$\\
Singh--Hagen pair & $A^{1,2},\,S^{1,2}$ & $\mu _1^2$: $6$, ${3}^{\times3}$, ${\frac{11}{5}}^{\times3}$; $\mu _2^2$: $6$, ${3}^{\times3}$, ${\frac{11}{5}}^{\times3}$\\
\end{tabular}
\end{ruledtabular}
\end{table*}

\begin{table}
\caption{Wall-clock time in seconds of each step, one fresh kernel per model, on an Intel Core Ultra 9 285H laptop (single core). SD: \texttt{SourceDeclare}; CSP: \texttt{CompSatProp}; $0$ and $m^2$: residues at the massless and massive poles; Tot.: sum.}
\label{tab:timing}
\begin{ruledtabular}
\begin{tabular}{lrrrrr}
Model & SD & CSP & $0$ & $m^2$ & Tot.\\
\hline
\multicolumn{6}{l}{\textit{Single-copy baselines}}\\
Proca & 0.0 & 0.1 & -- & 0.0 & 0.1\\
Massive 2-form & 0.2 & 0.5 & -- & 0.0 & 0.7\\
Fierz--Pauli & 0.2 & 1.4 & -- & 0.1 & 1.7\\
Massive 3-form & 4.5 & 4.7 & -- & 0.0 & 9.2\\
Fronsdal & 7.0 & 139.2 & 2.6 & -- & 148.8\\
Singh--Hagen & 6.5 & 47.2 & -- & 1.2 & 54.9\\
\addlinespace
\multicolumn{6}{l}{\textit{Vectors and scalars}}\\
Kinetic mixing & 0.0 & 0.7 & 0.1 & 0.2 & 1.0\\
Stueckelberg $Z'$ & 0.0 & 1.3 & 1.4 & 0.1 & 2.8\\
Maxwell ring, $N=4$ & 0.1 & 3.7 & 5.3 & 2.0 & 11.1\\
Proca triplet & 0.0 & 1.1 & -- & 2.5 & 3.6\\
Stueckelberg pair & 0.0 & 0.4 & 0.1 & 0.0 & 0.5\\
Two Maxwell fields & 0.0 & 0.4 & 0.0 & -- & 0.4\\
Scalar pair & 0.0 & 0.1 & 0.0 & 0.0 & 0.1\\
\addlinespace
\multicolumn{6}{l}{\textit{Antisymmetric rank 2}}\\
Kalb--Ramond & 0.2 & 0.7 & 0.0 & -- & 0.9\\
Stueckelberg 2-form & 0.2 & 2.1 & 0.2 & 0.0 & 2.5\\
Two 2-forms & 0.4 & 3.8 & 1.8 & 0.2 & 6.2\\
\addlinespace
\multicolumn{6}{l}{\textit{Symmetric rank 2}}\\
Bigravity & 0.5 & 27.4 & 11.2 & 1.5 & 40.6\\
Kinetic metric & 0.5 & 12.8 & 0.9 & -- & 14.2\\
Bigravity, $\alpha$ & 0.4 & 30.4 & 20.7 & 2.1 & 53.6\\
Trimetric star & 0.7 & 79.0 & 43.6 & 8.7 & 132.0\\
Three-site ring & 0.7 & 76.2 & 40.7 & 5.7 & 123.3\\
Aux.\ quadratic gravity & 0.4 & 18.7 & 1.2 & 0.9 & 21.2\\
FP violated (massless dir.) & 0.5 & 20.5 & 17.2 & 1.5 & 39.7\\
FP violated (massive dir.) & 0.5 & 36.3 & 27.0 & 4.0 & 67.8\\
Weyl pair & 0.4 & 32.5 & 0.4 & -- & 33.3\\
\addlinespace
\multicolumn{6}{l}{\textit{Rank 3}}\\
Two 3-forms & 9.9 & 39.4 & 1.1 & 0.1 & 50.5\\
Fronsdal pair & 14.0 & 804.5 & 27.4 & -- & 845.9\\
Singh--Hagen pair & 14.6 & 949.4 & -- & 26.4 & 990.4\\
\end{tabular}
\end{ruledtabular}
\end{table}

\paragraph*{Timing.} The full suite of Table~\ref{tab:timing} runs in $2657$\,s, about $44$ minutes. Models with fields up to rank 2 take from a fraction of a second (vector and scalar multiplets) to about two minutes
 (three gravitons); the two spin-3 pairs take $14$ and $16.5$ minutes. In most cases the largest share of the time is spent in \texttt{CompSatProp}, which builds the sector matrices, fixes the gauge and assembles the propagator; the exceptions are a few vector models, which run in seconds and where the residue extraction takes longer; 
 \texttt{SourceDeclare} never exceeds $15$\,s, and the residue extraction never exceeds one minute. The times refer to single runs. The helicity decomposition, run for the two Maxwell fields, the Kalb--Ramond field and bigravity, takes less than $0.5$\,s.

\subsection{Expected spectra}\label{sec:expected}
Some of the models used for testing have the form
\begin{equation}\label{eq:copytemplate}
\mathcal{L}=\sum_{a,b=1}^{N}\Big[K_{ab}\,\mathcal{K}(\Phi^{a},\Phi^{b})-\tfrac12\,M_{ab}\,\mathcal{M}(\Phi^{a},\Phi^{b})\Big],
\end{equation}
with $N$ copies of one representation, $\mathcal K$ and $\mathcal M$ the canonical single-copy kinetic and mass bilinears, $K = K^T$, $M = M^T$, and signs fixed so that $K = 1$, $M = m^2$ describes one healthy massive copy. 
Their spectrum follows from the generalized eigenproblem
\begin{equation}\label{eq:geneig}
\det\big(M-m_n^{2}K\big)=0,\qquad M v_n=m_n^{2}K v_n,
\end{equation}
a mode being a ghost when $v_n^T K v_n < 0$. Equation~\eqref{eq:geneig} then gives a useful ``hand-checkable'' prediction for (some of) our tests.

\subsection{Single-copy baselines}
Before the multi-copy runs we analysed one copy of each representation: the Proca field, the massive 2-form, Fierz--Pauli~\cite{Fierz:1939ix}, the massive 3-form, Fronsdal~\cite{Fronsdal:1978rb} and Singh--Hagen~\cite{Singh:1974qz}, with the normalizations of Eq.~\eqref{eq:copytemplate} (Table~\ref{tab:results}). They fix the conventions used below: every one reproduces the expected number of positive residues, and for Singh--Hagen the residue analysis returns the seven states of a massive spin-3 and no other pole.

\subsection{Vector multiplets}
\paragraph*{Kinetic mixing.} The dark-photon Lagrangian~\cite{Holdom:1985ag}
\begin{equation}
\mathcal{L}=-\tfrac14 F^{1}\!\cdot\!F^{1}-\tfrac14 F^{2}\!\cdot\!F^{2}-\tfrac{\varepsilon}{2}F^{1}\!\cdot\!F^{2}+\tfrac12 m^{2}A^{2}\!\cdot\!A^{2}
\end{equation}
has $K = \begin{pmatrix}1&\varepsilon\\ \varepsilon&1\end{pmatrix}$, $M = \mathrm{diag}(0, m^2)$. \KumII{} returns a massless vector (two residues) and a massive one at $m^2/(1-\varepsilon^2)$ with three residues $(1+\varepsilon^2)/(1-\varepsilon^2)$: healthy for $|\varepsilon|<1$, a tachyonic ghost for $|\varepsilon|>1$.

\paragraph*{Stueckelberg $Z'$.} Two vectors and one Stueckelberg scalar $\sigma$~\cite{Kors:2004dx},
\begin{equation}
\mathcal{L}=-\tfrac14 F^{1}\!\cdot\!F^{1}-\tfrac14 F^{2}\!\cdot\!F^{2}+\tfrac12\big(\partial\sigma+M_{1}A^{1}+M_{2}A^{2}\big)^2 ,
\end{equation}
give a massless vector and a massive one at $M_1^2+M_2^2$, with no $0^+$ pole: the scalar is eaten. The same happens for a single Stueckelberg pair built from the second copies of the vector and of the scalar.

\paragraph*{Mass matrices.} For three Proca fields with $M = m^2\begin{pmatrix}2&-1&0\\-1&2&-1\\0&-1&2\end{pmatrix}$ the code finds the three eigenvalues $m^2(2-\sqrt2)$, $2m^2$, $m^2(2+\sqrt2)$, each with three positive residues. The deconstructed Maxwell ring~\cite{Arkani-Hamed:2001kyx} describes a fifth dimension compactified on a circle and discretized into $N$ sites, each carrying a Maxwell field coupled to its nearest neighbours. For $N = 4$,
\begin{equation}
\mathcal{L}=\sum_{j=1}^{4}\Big[-\tfrac14 F^{j}\!\cdot\!F^{j}+\tfrac12 m^{2}\big(A^{j}-A^{j+1}\big)^2\Big],\quad A^{5}\equiv A^{1}.
\end{equation}
The mass matrix is diagonalized by the discrete Fourier modes $\sum_j e^{2\pi i jk/N}A^j$, with $m_k^2 = 4m^2\sin^2(\pi k/N)$ and $k = 0,\dots,N-1$, which approach a Kaluza--Klein tower, $m_k\propto k$, for $N\to\infty$. For $N = 4$ this predicts $0$, $2m^2$, $4m^2$, $2m^2$. The code returns exactly these poles, with two residues at $q^2 = 0$, six at the doubly degenerate $2m^2$ ($k = 1,3$) and three at $4m^2$.


\subsection{Antisymmetric rank-2 fields}
With $H_{\mu\nu\rho} = \partial_\mu B_{\nu\rho}+\partial_\nu B_{\rho\mu}+\partial_\rho B_{\mu\nu}$, the Lagrangian of the Kalb--Ramond field~\cite{Kalb:1974yc} and its mass term are
\begin{equation}
\mathcal{L}=\tfrac1{12}H_{\mu\nu\rho}H^{\mu\nu\rho}-\tfrac14 m^{2}B_{\mu\nu}B^{\mu\nu}.
\end{equation}
The massless field propagates a single state, dual to a scalar; in the helicity basis the residue is $4\,|\texttt{sb[0,5,B]}|^2$, the helicity-0 component $B_{12}$. The massive field propagates three states in the $1^+$ sector, while the $1^-$ sector is constant and does not propagate. The Stueckelberg form $-\tfrac14 m^2\big(B-F(V)/m\big)^2$ tests the vector--$B$ mixing projectors: it returns the same three states at $m^2$, and a pure-gauge massless pole with no residue. Two copies with $M = m^2\begin{pmatrix}1&-1\\-1&1\end{pmatrix}$ give the expected split into one massless state ($B^1 = B^2$) and three massive states at $2m^2$ ($B^1 = -B^2$).

\subsection{Multigraviton models}
The rank-2 symmetric bilinears are
\begin{align}
\mathcal{L}_{\rm EH}(h,h')=&\tfrac12\partial_\lambda h_{\mu\nu}\partial^\lambda h'^{\mu\nu}-\partial_\mu h^{\mu\lambda}\,\partial^\nu h'_{\nu\lambda}\non
&+\tfrac12\big(\partial_\mu h^{\mu\nu}\partial_\nu h'+\partial_\mu h'^{\mu\nu}\partial_\nu h\big)-\tfrac12\partial_\lambda h\,\partial^\lambda h',\\
\mathcal{M}(h,h')=&\,h_{\mu\nu}h'^{\mu\nu}-h\,h' .
\end{align}

\paragraph*{Kinetic metric.} With $K = \begin{pmatrix}1&\varepsilon\\ \varepsilon&1\end{pmatrix}$ and $M = 0$, the free theory behind the multi-graviton no-go theorem~\cite{Boulanger:2000rq}, the massless residues are $\{1,2\}/(1+\varepsilon)$ and $\{2,1\}/(1-\varepsilon)$: two gravitons for $|\varepsilon|<1$, one of them a ghost for $|\varepsilon|>1$.

\paragraph*{Bigravity.} The quadratic limit of bimetric gravity around Minkowski space~\cite{Hassan:2011zd,Hassan:2012wr}, with $\alpha = M_f/M_g$ the ratio of the two Planck masses, is
\begin{equation}
\mathcal{L}=\mathcal{L}_{\rm EH}(h,h)+\alpha^{2}\,\mathcal{L}_{\rm EH}(f,f)-\tfrac12 m^{2}\,\mathcal{M}(h-f,\,h-f).
\end{equation}
\KumII{} returns a massless graviton and a massive one at $m^2(1+\alpha^{-2})$, with five positive residues $\propto(1+\alpha^4)/\big(\alpha^2(1+\alpha^2)\big)$; at $\alpha = 1$ (equal Planck masses) it reproduces the \emph{Bigravity} entry of Table~\ref{tab:results}, with the massive pole at $2m^2$.

\paragraph*{Star, chain and ring.} With Fierz--Pauli links of strength $m^2$ between sites, $M = m^2 L$ with $L$ the graph Laplacian~\cite{Arkani-Hamed:2002bjr,Hinterbichler:2012cn,Baldacchino:2016jsz}. The trimetric star (equivalently, the three-site chain) gives the poles $0$, $m^2$, $3m^2$. The three-site ring gives $0$ and the doubly degenerate $3m^2$, with ten residues: two massive gravitons. These are the values $4m^2\sin^2(\pi k/3)$ for the ring and $4m^2\sin^2(\pi k/6)$ for the open chain, with $k = 0,1,2$, as for the Maxwell ring above.

\paragraph*{Auxiliary form of quadratic gravity.} The Lagrangian~\cite{Hindawi:1995an}
\begin{equation}
\mathcal{L}=\mathcal{L}_{\rm EH}(h,h)+2\,\mathcal{L}_{\rm EH}(h,\phi)+\tfrac12 m^{2}\,\mathcal{M}(\phi,\phi)
\end{equation}
has an indefinite $K = \begin{pmatrix}1&1\\1&0\end{pmatrix}$. \KumII{} returns a healthy massless graviton and the massive spin-2 ghost of Stelle gravity~\cite{Stelle:1976gc} at $m^2$, with five negative residues.

\paragraph*{Violated Fierz--Pauli tuning.} Write the mass term of two gravitons as $-\tfrac12\big(M_{ab}\,h^a_{\mu\nu}h^{b\,\mu\nu}-N_{ab}\,h^a h^b\big)$, with $h = h^\mu{}_\mu$; Fierz--Pauli tuning is $N = M$. For $M = m^2\begin{pmatrix}1&-1\\-1&1\end{pmatrix}$ and a violation along the massive direction, $N = (1+\delta)M$,
\begin{equation}
\begin{aligned}
\mathcal{L}=\sum_a\mathcal{L}_{\rm EH}(h^a,h^a)-\tfrac12 m^2\big[&(h^1-h^2)_{\mu\nu}(h^1-h^2)^{\mu\nu}\\
&-(1+\delta)(h^1-h^2)^2\big],
\end{aligned}
\end{equation}
\KumII{} finds the expected scalar ghost~\cite{VanNieuwenhuizen:1973fi}: a $0^+$ pole at $q^2=-(3+4\delta)m^2/\delta$ with residue $-(6+12\delta+7\delta^2)/(2\delta^2)<0$. A violation along the massless direction instead, $N = M+\delta\,m^2\,\mathrm{diag}(0,1)$, gives the massless combination a pure trace mass: the $0^+$ determinant becomes $12\,\delta\, m^6 q^2$, and no additional pole appears away from $q^2=0$. 

\paragraph*{Weyl multi-gravitons.} Two copies of linearized Weyl gravity with $k = \mathrm{diag}(1,-1)$~\cite{Boulanger:2002bt}, with $C^2$ written as $2(R_{\mu\nu}R^{\mu\nu}-R^2/3)$ up to the Gauss--Bonnet total derivative, produce double massless poles. \KumII{} detects the higher-order pole and does not return residues, as intended; the Laurent expansion is available in \texttt{LatestPropMassless}.

\subsection{Rank-3 multiplets}
\paragraph*{3-forms.} Two 3-forms with $\mathcal{L}=\sum_{a,b}\big[-\tfrac1{48}K_{ab}F^a\!\cdot\!F^b+\tfrac1{12}M_{ab}A^a\!\cdot\!A^b\big]$, $K = 1$ and $M = m^2\begin{pmatrix}1&-1\\-1&1\end{pmatrix}$, the field content of the Bousso--Polchinski landscape~\cite{Bousso:2000xa}, give one massive $0^-$ state at $2m^2$; the massless direction carries no state in $D = 4$.

\paragraph*{Kinetically mixed Fronsdal fields.} Two Fronsdal fields~\cite{Fronsdal:1978rb} with $K = \begin{pmatrix}1&\varepsilon\\ \varepsilon&1\end{pmatrix}$ give four massless residues, $\tfrac52\{1,1\}/(1+\varepsilon)$ and $\tfrac52\{1,1\}/(1-\varepsilon)$: two massless spin-3 fields for $|\varepsilon|<1$, one of them a ghost for $|\varepsilon|>1$.

\paragraph*{A pair of Singh--Hagen fields.} The most demanding case is a pair of Singh--Hagen fields~\cite{Singh:1974qz} rotated in copy space,
\begin{align}
\mathcal{L}=&\sum_{a}\Big[\mathcal{L}_{F}(\phi^{a},\phi^{a})-\partial\chi^{a}\!\cdot\!\partial\chi^{a}\Big]+4(M^{2})_{ab}\chi^{a}\chi^{b}\non
&+\tfrac12(M^{2})_{ab}\big(\phi^{a}_{\mu\nu\rho}\phi^{b\,\mu\nu\rho}-3\phi^{a}_{\mu}\phi^{b\,\mu}\big)-M_{ab}\,\phi^{a\,\mu}\partial_\mu\chi^{b},
\end{align}
with $\mathcal{L}_F$ the Fronsdal Lagrangian~\cite{Fronsdal:1978rb}, $\phi^a_\mu = \phi^{a\,\nu}{}_{\nu\mu}$, $M = R\,\mathrm{diag}(\mu_1,\mu_2)R^T$, $M^2 = R\,\mathrm{diag}(\mu_1^2,\mu_2^2)R^T$ and $R$ a rotation with $\cos\theta = 3/5$. The theory contains two rank-3 fields and two scalars; the $0^+$ sector is a $6\times6$ matrix. \KumII{} returns exactly two massive spin-3 states at $\mu_1^2$ and $\mu_2^2$, each with seven positive residues; the $2^+$, $1^-$ and $0^+$ determinants are constant, so these sectors do not propagate.

\section{Conclusions}
Until a few years ago, the spectral study of new and promising models was limited by the complexity of high-rank representations and of multi-field candidates. Analyses were often tuned to fall into controlled templates,
 or relied on shortcuts, such as inferring the sign of the norm of a state from the trace of the corresponding spin-parity matrices~\cite{VanNieuwenhuizen:1973fi,Sezgin:1979zf,Sezgin:1981xs}. 

Methods based on the saturated propagator remove the need for these shortcuts, as established in Refs.~\cite{Marzo:2021esg,Barker:2024juc} and put into practice with the releases of \texttt{PSALTer} and \Kum{}~\cite{Marzo:2026yjg}. What remains is mostly a problem of scale. The first release of \Kum{} was a proof of existence for an algorithm built directly on the field components, and some of its limitations were left for future work. With \KumII{} we have removed one of the most evident, the restriction to a single copy of each field.

The extension is light. The spin projectors act on Lorentz indices only, so the copy structure enters exclusively through the matrices of each spin-parity sector, and the same routines handle any number of copies. We have also added the antisymmetric rank-2 field, the only representation up to rank 2 missing from the first release. The benchmark models, from kinetically mixed vectors to a pair of massive spin-3 fields, reproduce the spectra known in closed form. On a laptop, they take at most about two minutes for fields up to rank 2, and about a quarter of an hour for pairs of spin-3 fields.

The same structure leaves a simple route to further generalizations. Parity-odd operators and fields of higher rank mainly require new projectors, while dimensions other than four would also require adapting the frames in which the components are evaluated.
In all these directions, the availability of two independent tools, \Kum{} and \texttt{PSALTer}, remains a valuable source of cross-checks and often the most practical path to a reliable computation of the spectrum.

\begin{acknowledgments}
I am grateful to Will Barker for useful discussions.
This work was supported by the Estonian Research Council grant PRG1677.
\end{acknowledgments}

\bibliography{bibl}

\end{document}